\documentclass[11pt,a4paper]{article}
\usepackage[T1]{fontenc}
\usepackage[utf8]{inputenc}
\usepackage{lmodern}
\usepackage[margin=1in]{geometry}
\usepackage{amsmath,amssymb,amsthm}
\usepackage{graphicx}
\usepackage{microtype}
\usepackage{xcolor}
\usepackage[framemethod=default]{mdframed}
\usepackage{enumitem}
\usepackage[labelfont=bf,labelsep=period,font=small]{caption}
\usepackage[hidelinks]{hyperref}
\hypersetup{pdftitle={The other side of plasticity: when change turns inside},pdfauthor={Igor Branchi}}
\newtheorem{lemma}{Lemma}
\newtheorem{proposition}{Proposition}
\newtheorem{corollary}{Corollary}

\newmdenv[backgroundcolor=black!4,linewidth=0pt,innerleftmargin=9pt,innerrightmargin=9pt,innertopmargin=9pt,innerbottommargin=9pt,skipabove=12pt,skipbelow=12pt]{infobox}
\title{\textbf{The other side of plasticity:}\\[2pt] when change turns inside}
\author{Igor Branchi\thanks{Correspondence: igor.branchi@iss.it. ORCID: 0000-0003-4484-3598.}\\[6pt]
\normalsize Center for Behavioral Sciences and Mental Health,\\
\normalsize Istituto Superiore di Sanit\`a, Viale Regina Elena 299, 00161 Rome, Italy}
\date{December 2026}

\begin{document}
\maketitle

\begin{abstract}
Plasticity is defined as inverse configurational constraint (\hyperlink{ref4}{Branchi, 2026a}). When all structural coefficients keep their relative proportions, higher plasticity lowers every positive finite structural barrier that separates the current state of a system from its alternatives. This is only one side of its effect. The same constraint also limits partial alternatives, in which a part of the system changes functional state while the rest retains its own. Here I show that, under the same condition, the barriers toward collective and partial alternatives obey one scaling law. Doubling plasticity halves both. Under a common accessibility criterion, which of the two becomes accessible first depends on the proportions among the coefficients, not on plasticity. When only the coupling between elements is weakened, a minimal model shows that, under stated conditions, a change in one element is transmitted progressively less to the others, and the system divides, at a fixed level of transmission, into blocks that can only split further. When the elements have alternatives of their own, an exactly solvable two-element model shows that weakening coupling below a threshold also creates new strict local minima, in which one element has changed functional state and the other has not, while the collective minima persist. As plasticity increases, change can turn inside.
\end{abstract}

\section{Introduction}

Plasticity can be defined as the inverse magnitude of configurational constraint within a declared structural representation (\hyperlink{ref4}{Branchi, 2026a}), extending its earlier network formulation (\hyperlink{ref2}{Branchi, 2022}, \hyperlink{ref3}{2023}, \hyperlink{ref5}{2026b}). This makes it a prospective measure, which can be assessed before change occurs. When all structural coefficients keep their relative proportions, higher plasticity lowers the structural barriers that separate the current configuration of a system from its alternatives. With a fixed accessibility criterion, the accessible repertoire can therefore expand and cannot shrink (\hyperlink{ref4}{Branchi, 2026a}).

That result describes the system as a unit facing its alternatives. It is silent on what the same weakening of constraint does to the unit itself. A rigid body moves as one because its parts constrain one another. The structural organization that makes departure from the current basin costly also constrains what each part can do on its own. Weakening it can therefore have a second consequence. It can lower the cost of the alternatives that belong to the parts.

This paper examines three consequences of weakening configurational constraint, obtained under different structural conditions. The first concerns accessibility. When all structural coefficients keep their relative proportions, higher plasticity lowers the barriers toward partial alternatives by the same factor as those toward collective alternatives. The second concerns transmission. Once coupling is weak enough, a change imposed on one element is transmitted progressively less to the others as coupling weakens further, and at a fixed level of transmission the system divides into blocks that can only split further. The third concerns the emergence of new minima. When the elements possess alternatives of their own, weaker coupling can create strict local minima in which a part maintains an alternative while the rest of the system retains its functional state. Each result holds under its own stated assumptions. Together they identify conditions under which the possibilities for change extend beyond the system as a whole to include its parts.

\section{Framework}

The definitions used below follow previous work (\hyperlink{ref4}{Branchi, 2026a}) and are restated here so that the proofs are self-contained.

A system occupies a basin \(a\) of a configurational space \(\mathcal{X}\), with minimum \(x_{a}^{\star}\). A functional map \(\varphi\) assigns to each configuration a functional outcome, and configurations with the same outcome realize the same alternative. Within a declared structural representation \(\mathcal{B} = \{f_{\alpha}\}_{\alpha = 1}^{m}\), made of \(m\) structural components \(f_{\alpha}\), the structural cost landscape is

\[V\left( x,\mathbf{J} \right) = \sum_{\alpha = 1}^{m}J_{\alpha}f_{\alpha}(x)\]
where \(J_{\alpha}\) is the coefficient of component \(f_{\alpha}\) and \(\mathbf{J}\) collects the coefficients. Each structural component is normalized according to a fixed convention shared by the comparison class, so that the magnitude of the coefficients is well defined. The magnitude of configurational constraint and plasticity are

\[C = \frac{1}{m}\sum_{\alpha = 1}^{m}\left| J_{\alpha} \right|,\quad\quad P = \frac{1}{C}\]

I assume \(C > 0\), with \(C = 0\) understood as the limiting case \(P \rightarrow \infty\). Writing \(\mathbf{J} = C\widehat{\mathbf{J}}\), with \(\widehat{\mathbf{J}}\) normalized to unit mean magnitude, separates the magnitude of constraint from its normalized architecture. Systems that share \(\widehat{\mathbf{J}}\) and differ in \(C\) lie on a structural ray, along which all coefficients keep their relative proportions and only their overall magnitude changes.

A path \(\gamma\) is a route through configurational space, continuous in a continuous space and a sequence of declared elementary moves in a discrete one, and \(s\) indexes the positions along it. For an alternative \(\mu\), let \(\Gamma_{a\mu}\) be the set of admissible paths, that is, the paths that start at \(x_{a}^{\star}\) and end in a configuration that realizes \(\mu\). The structural barrier toward \(\mu\) is the minimax cost used in the analysis of energy landscapes (\hyperlink{ref12}{Wales, 2003}),

\[\Delta_{a\mu}\left( \mathbf{J} \right) = \inf_{\gamma \in \Gamma_{a\mu}}\,\sup_{s}\left[ V\left( \gamma(s),\mathbf{J} \right) - V\left( x_{a}^{\star},\mathbf{J} \right) \right]\]

If no admissible path exists, the barrier is infinite.

\begin{lemma}[Scaling of structural barriers]
Suppose that every landscape-forming term belongs to the coefficient vector being rescaled, and that the occupied basin, its minimum and the admissible paths are identified by rules invariant under positive rescaling of the landscape. Then for every \(\lambda > 0\) and every alternative \(\mu\) of a functional map fixed in advance,
\[\Delta_{a\mu}\left( \lambda\mathbf{J} \right) = \lambda\,\Delta_{a\mu}\left( \mathbf{J} \right)\]
with the convention \(\lambda\infty = \infty\).
\end{lemma}

\begin{proof}
The landscape is linear in the coefficients, so \(V\left( x,\lambda\mathbf{J} \right) = \lambda V\left( x,\mathbf{J} \right)\). Multiplication by a positive number commutes with the supremum along each path and with the infimum over paths. Zero and infinite barriers are left unchanged.
\end{proof}

The proof does not depend on how the destination set is chosen, provided that it is fixed in advance. The lemma therefore holds for any declared destination set, not only for the alternatives of \(\varphi\). On a structural ray, with \({\widehat{\Delta}}_{a\mu} = \Delta_{a\mu}(\widehat{\mathbf{J}})\), it gives

\[\Delta_{a\mu} = \frac{{\widehat{\Delta}}_{a\mu}}{P}\]

This is the scaling result of previous work (\hyperlink{ref4}{Branchi, 2026a}). It is restated with its proof because the results below apply the same argument to a different family of destinations.

Finally, a structural accessibility criterion \(\theta > 0\), fixed in common cost units, declares which barriers count as low enough. An alternative \(\mu\) is accessible when \(\Delta_{a\mu} \leq \theta\), and the accessible repertoire is the set of accessible alternatives,

\[\mathcal{R}_{a}(P,\theta) = \{\mu:\Delta_{a\mu} \leq \theta\}\]

A zero barrier is therefore accessible for every \(P > 0\), and an infinite barrier for no finite \(P\).

\section{The partial-alternative spectrum}

The alternatives of Section~2 are functional outcomes of the system, defined without reference to its parts.

To refer to the parts, let the system consist of \(n\) declared elements. A part is a non-empty proper subset \(A\) of the declared elements. A collective alternative is one in which the system changes functional state as a whole. A partial alternative \(\nu\) is a functionally meaningful alternative that a part realizes on its own while the rest of the system retains its current functional state. It is specified by its part and by a declared destination set \(D_{\nu}\), the set of configurations that realize it. A part can have several functionally distinct partial alternatives, each with its own destination set. The sets \(D_{\nu}\) are fixed in advance, like the functional map \(\varphi\). Intermediate configurations along a path need not belong to any of them.

\textbf{Definition.} The partial-alternative barrier toward \(\nu\) is the minimax structural barrier from \(x_{a}^{\star}\) to its destination set \(D_{\nu}\),

\[\Delta_{a\nu}\left( \mathbf{J} \right) = \inf_{\gamma \in \Gamma_{a\nu}}\,\sup_{s}\left[ V\left( \gamma(s),\mathbf{J} \right) - V\left( x_{a}^{\star},\mathbf{J} \right) \right]\]
where \(\Gamma_{a\nu}\) is the set of admissible paths that start at \(x_{a}^{\star}\) and end in \(D_{\nu}\). Its normalized value is \({\widehat{\Delta}}_{a\nu} = \Delta_{a\nu}(\widehat{\mathbf{J}})\).

\(\Delta_{a\nu}\) is the structural cost that the present configuration imposes on a part realizing the alternative \(\nu\) of its own. It is computed on the full structural landscape. It therefore includes any cost the part would face in isolation, together with the cost due to its relations with the rest of the system, and it is not by itself a measure of cohesion. With the accessibility criterion \(\theta\) of Section~2, the partial alternative \(\nu\) is accessible when \(\Delta_{a\nu} \leq \theta\).

\begin{proposition}[Plasticity orders the partial-alternative spectrum]
Under the assumptions of Lemma~1, for systems on the same structural ray that share the declared partial alternatives, every partial alternative \(\nu\) satisfies
\[\Delta_{a\nu} = \frac{{\widehat{\Delta}}_{a\nu}}{P}.\]
\end{proposition}

\begin{proof}
The destination sets are fixed in advance, so the argument of Lemma~1 applies with \(D_{\nu}\) as the destination set.
\end{proof}

Doubling plasticity halves every positive finite partial-alternative barrier, as it halves every positive finite barrier toward a collective alternative. The same scalar orders both spectra.

\begin{corollary}[Accessible partial alternatives are nested]
Under the assumptions of Proposition~1, consider two systems, or one system at two levels of plasticity, with plasticity \(P^{(1)}\) and \(P^{(2)}\) and a common criterion \(\theta\). Let the accessible partial repertoire \(\mathcal{R}_{a}^{\mathrm{p}}(P,\theta)\) be the set of partial alternatives \(\nu\) with \(\Delta_{a\nu} \leq \theta\), that is, those accessible at plasticity \(P\). If \(P^{(2)} > P^{(1)}\), then
\[\mathcal{R}_{a}^{\mathrm{p}}\left( P^{(1)},\theta \right) \subseteq \mathcal{R}_{a}^{\mathrm{p}}\left( P^{(2)},\theta \right).\]
\end{corollary}

\begin{proof}
By Proposition~1, the condition \(\Delta_{a\nu} \leq \theta\) is equivalent to \({\widehat{\Delta}}_{a\nu} \leq P\theta\), which is preserved when \(P\) increases.
\end{proof}

A partial alternative with a positive finite normalized barrier becomes accessible at

\[P_{a\nu}^{\star} = \frac{{\widehat{\Delta}}_{a\nu}}{\theta}\]
and remains so for every larger \(P\). With a zero barrier it is accessible at every \(P\), and with an infinite barrier at none. For fixed declared alternatives, the order in which partial alternatives become accessible is fixed by the normalized architecture. Partial-alternative barriers thus decrease continuously with \(P\), while the set of accessible partial alternatives changes discretely, each time a barrier crosses \(\theta\).

\begin{proposition}[Window of exclusively collective accessibility]
Assume that the declared collective and partial alternatives form two finite, non-empty families. Let \({\widehat{\Delta}}_{c}\) be the smallest normalized barrier among the collective alternatives and \({\widehat{\Delta}}_{p}\) the smallest normalized barrier among the declared partial alternatives. At least one collective alternative is accessible and no partial alternative is accessible exactly when
\[\frac{{\widehat{\Delta}}_{c}}{\theta} \leq P < \frac{{\widehat{\Delta}}_{p}}{\theta}.\]
\end{proposition}

\begin{proof}
By Lemma~1, a collective alternative \(\mu\) is accessible exactly when \(P \geq {\widehat{\Delta}}_{a\mu}/\theta\). By Proposition~1, a partial alternative \(\nu\) is accessible exactly when \(P \geq {\widehat{\Delta}}_{a\nu}/\theta\). Some collective alternative meets the first condition when \(P \geq {\widehat{\Delta}}_{c}/\theta\), and no partial alternative meets the second when \(P < {\widehat{\Delta}}_{p}/\theta\).
\end{proof}

The window is non-empty only if \({\widehat{\Delta}}_{c} < {\widehat{\Delta}}_{p}\). This is a property of the normalized architecture and of the declared alternatives, not of plasticity. When the window is non-empty, below its lower boundary no declared collective or partial alternative is accessible. Inside the window, at least one collective alternative is accessible while no partial alternative is. Above its upper boundary, partial alternatives are accessible as well. The window is therefore a regime of exclusively collective accessibility. At least one declared collective alternative is accessible while no declared partial alternative is. When the declared collective alternatives represent coherent transformations of the system as a whole, this window provides a structural condition for coherent change. When no window exists, a partial alternative becomes accessible no later than a collective one.

Which family becomes accessible first thus depends on the architecture. What does not depend on it is the direction. Increasing plasticity never removes an accessible alternative. Beyond the window, further increases in plasticity can make additional partial alternatives accessible as their thresholds are crossed.

\section{Beyond the structural ray: a minimal coupling model}

The structural ray is the setting in which the common scaling is exact. It is a tool of the proof, not the substance of the idea. On a structural ray every coefficient is rescaled, so basins are never created or destroyed. Many network representations hold one term fixed, the intrinsic restoring rate of each element, and rescale only the coupling between elements. This variation is not the uniform rescaling assumed by Lemma~1, so its exact barrier-scaling result does not apply. A minimal model of this kind shows the same principle from another direction. In it, what is weakened is specifically the coupling between elements. Under the conditions specified below, weakening coupling reduces transmission between elements and, below a threshold, leaves the rest state as the only equilibrium. The existence of non-zero equilibria, when they occur, does not by itself establish whether they represent collective functional alternatives as defined in Section~3.

Consider \(n\) elements with states \(x_{i}\), measured as deviations from a rest state, so that the rest state is \(x = 0\). Each element returns to rest at the intrinsic restoring rate \(r > 0\) and receives input from the others through the coupling matrix \(W\), with entries \(w_{ij}\) and \(w_{ii} = 0\), and a response function \(f\). The response function is a scalar function applied to each element separately, so that \(f(x)\) denotes the vector with components \(f\left( x_{i} \right)\). It is distinct from the structural components \(f_{\alpha}\) of Section~2. The equilibria satisfy

\[r\, x_{i} = \sum_{j}w_{ij}\, f\left( x_{j} \right)\]
with \(f(0) = 0\) and \(\left| f(u) \right| \leq |u|\) for every scalar \(u\). This is the equilibrium condition of a standard class of network models with graded response (\hyperlink{ref6}{Hopfield, 1984}). Write \(W = \widehat{W}/P_{\mathrm{coup}}\), where \(\widehat{W}\) is the coupling matrix normalized so that the mean magnitude of the couplings is one. \(P_{\mathrm{coup}}\) is then the inverse mean coupling magnitude, that is, the coupling-based realization of plasticity used here. Varying \(P_{\mathrm{coup}}\) at fixed \(\widehat{W}\) and fixed \(r\) defines a coupling ray. Along a coupling ray, the normalized coupling matrix remains fixed, while the magnitude of coupling changes relative to the fixed intrinsic terms. Consequently, the relative weighting of intrinsic and coupling terms changes, even though the normalized coupling architecture does not. Let \(\lambda_{\max}(W)\) denote the largest real part of the eigenvalues of \(W\), and define the branching value

\[\sigma = \frac{\lambda_{\max}(W)}{r}\]

Along a coupling ray \(\lambda_{\max}(W) = \lambda_{\max}(\widehat{W})/P_{\mathrm{coup}}\), so that

\[\sigma = \frac{P_{\mathrm{coup,opt}}}{P_{\mathrm{coup}}},\quad\quad P_{\mathrm{coup,opt}} = \frac{\lambda_{\max}(\widehat{W})}{r}\]

\(P_{\mathrm{coup,opt}}\) is the coupling-based plasticity at which \(\sigma = 1\). It corresponds to the notion of optimal plasticity (\hyperlink{ref5}{Branchi, 2026b}). \(P_{\mathrm{coup}}\) captures cross-coupling alone. When self-coupling, here represented by \(r\), is also included in the configurational constraint (\hyperlink{ref4}{Branchi, 2026a}), the two measures of plasticity increase together along a coupling ray, although not proportionally. Their values of optimal plasticity differ but correspond to the same critical threshold, \(\sigma = 1\). Below threshold means \(\sigma < 1\), that is, weak coupling and \(P_{\mathrm{coup}} > P_{\mathrm{coup,opt}}\). Above threshold means \(\sigma > 1\), that is, strong coupling and \(P_{\mathrm{coup}} < P_{\mathrm{coup,opt}}\). The term branching value follows the branching parameter of neuronal avalanches (\hyperlink{ref1}{Beggs and Plenz, 2003}). That the largest eigenvalue of the coupling matrix sets the critical point of a network is an established result (\hyperlink{ref9}{Larremore et al., 2011}).

\begin{proposition}[Uniqueness of the rest equilibrium below threshold]
For symmetric \(W\) with non-negative entries and \(\sigma < 1\), the rest state is the only equilibrium.
\end{proposition}

\begin{proof}
Let \(\lVert \cdot \rVert\) denote the Euclidean norm of a vector and the corresponding norm of a matrix. For such \(W\), by Perron--Frobenius and symmetry (\hyperlink{ref7}{Horn and Johnson, 2012}), the largest eigenvalue equals the norm of \(W\), and \(\lVert f(x) \rVert \leq \lVert x \rVert\) because \(\left| f\left( x_{i} \right) \right| \leq \left| x_{i} \right|\) for every element. At any equilibrium,

\[r\, \lVert x \rVert = \lVert Wf(x) \rVert \leq \lambda_{\max}(W)\, \lVert f(x) \rVert \leq \lambda_{\max}(W)\, \lVert x \rVert\]

Dividing by \(r\) gives \((1 - \sigma) \lVert x \rVert \leq 0\), hence \(x = 0\).
\end{proof}

Thus \(\sigma < 1\) is a sufficient condition for the uniqueness of the rest state. This norm argument does not by itself show that a non-zero equilibrium appears as soon as \(\sigma > 1\). When \(f'(0) = 1\) and a branch of non-zero equilibria emerges supercritically through a real leading eigenmode, \(\sigma = 1\) is also the bifurcation threshold at which those equilibria appear.

Below threshold, under the hypotheses of Proposition~3, there is no second equilibrium toward which an equilibrium-to-equilibrium transition or barrier could be defined. A transition to another equilibrium is therefore not improbable. It is undefined.

Fragmentation has a precise meaning in this model. The parts of a system form a whole to the extent that a change in one of them drags the others. Let the response be linear, \(f(u) = u\), and let element \(j\) be held at a displacement \(x_{j} = \delta > 0\) by an external action while the other elements settle at equilibrium. The transmission gain from \(j\) to \(i\) is

\[K_{ij} = \frac{x_{i}}{\delta}\]

It measures how much of a change imposed on \(j\) is taken up by \(i\). It is a relational quantity, and it provides an operational measure of the cohesion between elements in this model.

\begin{proposition}[Between two elements, transmission is inversely proportional to coupling-based plasticity]
Consider two elements with symmetric positive coupling \(w_{12} = w_{21} = w > 0\) and linear response. If the first element is held at displacement \(x_{1} = \delta\), the second settles at \(x_{2} = \sigma\,\delta\), so that
\[K_{21} = \sigma = \frac{P_{\mathrm{coup,opt}}}{P_{\mathrm{coup}}}.\]
\end{proposition}

\begin{proof}
The equilibrium condition of the second element is \(r\, x_{2} = w\,\delta\), and for two elements \(\sigma = w/r\).
\end{proof}

For two elements, doubling coupling-based plasticity halves the transmission gain. In a network the gain between two elements also depends on the walks that connect them through the other elements, where a walk is a sequence of links that may pass more than once through the same intermediate element.

\begin{proposition}[In a network, transmission decreases as coupling-based plasticity increases]
Let \(W\) be symmetric with non-negative entries, let the response be linear and let \(\sigma < 1\). For any two distinct elements \(i\) and \(j\),
\[K_{ij} = \sum_{k \geq 1}\frac{c_{ij}^{(k)}}{\left( rP_{\mathrm{coup}} \right)^{k}}\]
where \(c_{ij}^{(k)} \geq 0\) is the sum, over all walks of \(k\) links from \(j\) to \(i\) that do not revisit \(j\), of the products of the normalized couplings \(\widehat{w}\) along the walk. Consequently every transmission gain decreases as \(P_{\mathrm{coup}}\) increases wherever it is positive, it tends to zero as \(P_{\mathrm{coup}} \rightarrow \infty\), and it is at least halved when \(P_{\mathrm{coup}}\) is doubled,
\[K_{ij}\left( 2P_{\mathrm{coup}} \right) \leq \frac{K_{ij}\left( P_{\mathrm{coup}} \right)}{2}.\]
\end{proposition}

\begin{proof}
With \(x_{j} = \delta\) held fixed, every other element satisfies \(r\, x_{i} = w_{ij}\,\delta + \sum_{l \neq j}w_{il}\, x_{l}\). Substituting this condition into itself repeatedly expresses \(x_{i}\) as a sum over the walks from \(j\) to \(i\) through the other elements. A walk of \(k\) links contributes the product of its couplings divided by \(r^{k}\), and each coupling equals \(\widehat{w}/P_{\mathrm{coup}}\), which gives the series. The series converges because removing an element from a symmetric non-negative matrix does not increase its largest eigenvalue (\hyperlink{ref7}{Horn and Johnson, 2012}), so that the remaining network is also below threshold. All terms are non-negative and each decreases with \(P_{\mathrm{coup}}\). The product \(P_{\mathrm{coup}}\, K_{ij}\) is a sum of terms proportional to \(P_{\mathrm{coup}}^{- (k - 1)}\) and therefore does not increase with \(P_{\mathrm{coup}}\), which gives the last inequality and the limit.
\end{proof}

A walk of \(k\) links thus contributes in proportion to \(P_{\mathrm{coup}}^{- k}\). The direct link contributes exactly as \(1/P_{\mathrm{coup}}\), and an element at graph distance \(d\) from the perturbed one receives at leading order a share proportional to \(P_{\mathrm{coup}}^{- d}\). A sum over walks in which each additional link is attenuated by a constant factor is the structure of the status index of Katz (\hyperlink{ref8}{Katz, 1953}). Near threshold a gain can exceed one, because many walks add up. The result is therefore not that transmission is small below threshold. It is that transmission decreases as coupling-based plasticity increases.

The decrease is continuous. A division of the system into parts appears when a resolution is fixed. Declare a transmission criterion \(\varepsilon > 0\). Two elements \(i\) and \(j\) are linked at resolution \(\varepsilon\) when \(K_{ij} \geq \varepsilon\) or \(K_{ji} \geq \varepsilon\). A block is a largest set of elements connected to one another by chains of linked pairs. The blocks divide the system into parts whose elements remain connected through such chains at that resolution, while no linked pair crosses between different blocks.

\begin{corollary}[Blocks can only split]
Under the hypotheses of Proposition~5, with a fixed criterion \(\varepsilon\), two elements that belong to different blocks at plasticity \(P_{\mathrm{coup}}\) belong to different blocks at every larger \(P_{\mathrm{coup}}\). For \(P_{\mathrm{coup}}\) large enough every element is a block of its own.
\end{corollary}

\begin{proof}
By Proposition~5 no transmission gain increases with \(P_{\mathrm{coup}}\). A pair that is not linked at plasticity \(P_{\mathrm{coup}}\) is therefore not linked at any larger \(P_{\mathrm{coup}}\), and chains of linked pairs can only be lost. Since every gain tends to zero, eventually no pair is linked.
\end{proof}

This is fragmentation in this relational sense, at the declared resolution \(\varepsilon\). Weaker coupling gives weaker mutual transmission, and weaker mutual transmission gives growing independence of the parts. Because links can only be lost as coupling-based plasticity increases, each block can only split into smaller blocks. Fragmentation is therefore hierarchical and, for sufficiently large \(P_{\mathrm{coup}}\), ends at the single elements. For fixed \(r\) and \(\varepsilon\), the order in which blocks split is determined by the normalized coupling matrix \(\widehat{W}\).

The dependence on a resolution is not an artifice. Couplings that are rescaled as \(1/P_{\mathrm{coup}}\) do not vanish at any finite \(P_{\mathrm{coup}}\), so the influences between elements become arbitrarily small without becoming exactly zero. Absolute independence at finite \(P_{\mathrm{coup}}\) therefore does not follow in general. What follows is fragmentation at a declared resolution, and independence of every element in the limit \(P_{\mathrm{coup}} \rightarrow \infty\).

That a system whose parts are weakly linked behaves as a set of nearly independent subsystems is the notion of near decomposability (\hyperlink{ref11}{Simon and Ando, 1961}; \hyperlink{ref10}{Simon, 1962}). In that work the weak links are given and the result separates short-run from long-run dynamics. Here all couplings are weakened together, and the result is a nested sequence of divisions at a declared resolution, obtained without reference to time.

\begin{figure}[!t]
\centering
\includegraphics[trim=43 30 72 36,clip,width=\textwidth]{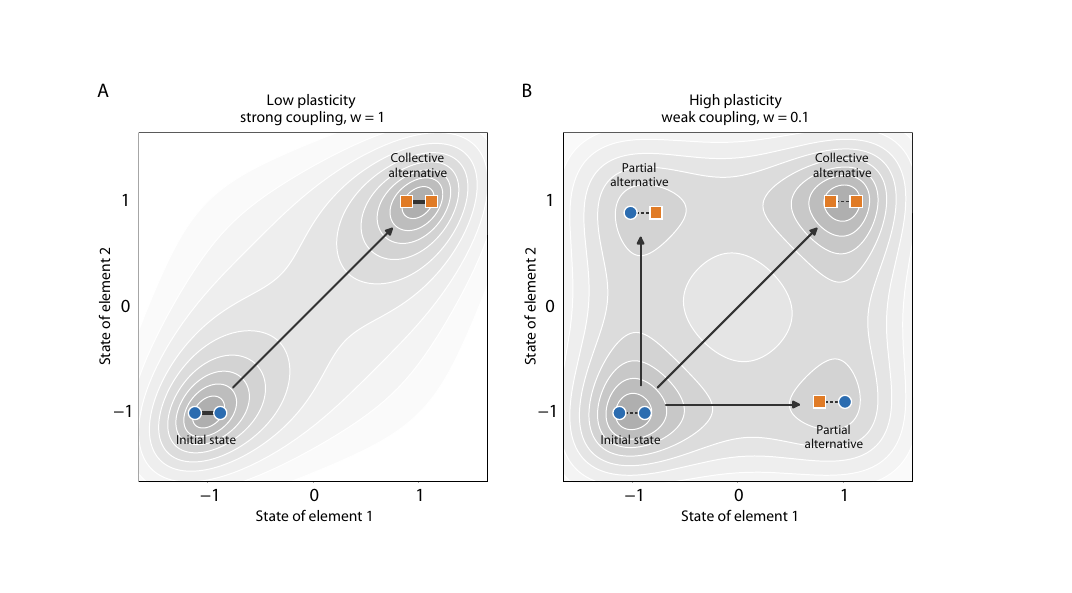}
\caption{\textbf{When change turns inside.} Structural landscape of the two-element model of Box~1, seen from above, at low and high plasticity. Plasticity is varied by changing the coupling \(w\), with the intrinsic terms held fixed. The axes show the states of the two elements, \(x_{1}\) and \(x_{2}\), so that each point is a configuration of the system. Darker shading indicates lower structural cost, on the same scale in both panels. The linked symbols represent element 1 (left) and element 2 (right). Blue circles indicate the initial functional state and orange squares the alternative one. The link is thick when coupling is strong and dashed when it is weak. Arrows connect the initial state to its alternatives and do not represent computed paths. (A) Low plasticity. With strong coupling, \(w = 1\), the only alternative minimum corresponds to collective change, in which both elements change functional state. (B) High plasticity. With weak coupling, \(w = 0.1\), below the threshold \(w = 1/3\), the collective alternative persists and two additional strict local minima correspond to partial alternatives, in which one element changes functional state while the other retains its own.}
\label{fig:1}
\end{figure}

Propositions~3 to 5 and Corollary~2 do not by themselves establish that change becomes internal. They show that sufficiently weak coupling leaves the rest state as the only equilibrium, and that the elements drag one another progressively less, until at any declared resolution the system divides into separate blocks. In this model an isolated element has only its rest state, so weaker coupling cannot give the parts alternatives of their own. Box~1 gives an explicit case in which each element has two states of its own. There, weakening coupling also reduces transmission and, below a threshold, creates strict local minima in which one element has changed functional state (Figure~\ref{fig:1}).

\clearpage
\begin{infobox}
\small
\noindent\textbf{Box~1. When change turns inside: the emergence of stable partial alternatives}

Consider two elements with states \(x_{1}\) and \(x_{2}\), each with two intrinsic alternatives, at \(-1\) and \(+1\). Their structural landscape is

\[V(x_{1},x_{2}) = \frac{(x_{1}^{2} - 1)^{2}}{4} + \frac{(x_{2}^{2} - 1)^{2}}{4} + \frac{w}{2}(x_{1} - x_{2})^{2}\]
where \(w \geq 0\) is the coupling strength. The first two terms are the intrinsic terms and remain fixed. The third is the coupling term, which adds a cost when the elements differ. Weakening it defines a coupling ray, with coupling-based plasticity \(P_{\mathrm{coup}} = 1/w\) for \(w > 0\), and \(P_{\mathrm{coup}} \rightarrow \infty\) as \(w \rightarrow 0\).

The functional state of each element is the sign of its variable. Relative to the initial configuration \((-1, -1)\), the configuration \((+1, +1)\) represents a collective alternative, in which both elements change functional state. Configurations with opposite signs represent partial alternatives, in which one element changes functional state while the other retains its own. A strict local minimum is a configuration from which every sufficiently small displacement raises the structural cost.

\emph{Stable partial alternatives.} The aligned configurations \((-1, -1)\) and \((+1, +1)\) are strict local minima for every \(w \geq 0\). At these configurations the curvature of the landscape is \(2\) when the elements move together and \(2 + 2w\) when they move apart. Both are positive. Anti-aligned equilibria, with \(x_{2} = - x_{1}\), exist for \(w < 1/2\), at \((a, -a)\) and \((-a,a)\), with \(a = \sqrt{1 - 2w}\). At these configurations the curvature is \(2 - 6w\) when the elements move together and \(2 - 4w\) when they move apart. Both are positive only when \(w < 1/3\). The anti-aligned configurations are therefore strict local minima exactly when

\[w < \frac{1}{3}, \qquad \text{that is,} \qquad P_{\mathrm{coup}} > 3\]

For \(1/3 \leq w < 1/2\) they are equilibria but not minima. No other equilibrium is a minimum.\textsuperscript{1} Weakening coupling below \(1/3\) therefore creates two partial minima, while the two collective minima persist (Figure~\ref{fig:1}).

\emph{Transmission between elements.} Starting from \((-1, -1)\), hold the first element at \(x_{1} = - 1 + \delta\) and let the second element take the position \(x_{2} = - 1 + \eta\) that minimizes the structural cost. To first order in \(\delta\), this gives \((2 + w)\eta = w\delta\). The transmission gain is therefore

\[K = \lim_{\delta \rightarrow 0}\frac{\eta}{\delta} = \frac{w}{2 + w} = \frac{1}{1 + 2P_{\mathrm{coup}}}\]

Transmission decreases continuously as coupling-based plasticity increases. The value \(2\) is the intrinsic curvature of each element at its state and plays the role of the restoring rate \(r\) of the linear model. \(K\) differs from the gain \(w/r\) of Proposition~4 because, in this landscape, the coupling also adds to the local resistance of the second element.

\emph{Interpretation.} Weakening coupling has two distinct consequences in this model. The elements respond progressively less to one another, and configurations in which they occupy different functional states can become strict local minima. Both consequences come from the same parameter, but reduced transmission does not by itself imply the emergence of partial minima. On the structural ray of Section~3, basins are never created or destroyed. On the coupling ray, the relative weighting of intrinsic and coupling terms changes, and this allows new minima to appear. The aligned minima persist, while new partial minima emerge within the system. Thus, increasing coupling-based plasticity can expand the possibilities for change beyond coordinated transformations of the whole, to include alternatives that a part can maintain while the rest of the system retains its functional state. Change can turn inside.

{\footnotesize \textsuperscript{1} Writing \(s = (x_{1} + x_{2})/2\) and \(d = (x_{1} - x_{2})/2\), the remaining equilibria with \(s \neq 0\) and \(d \neq 0\) exist only for \(w < 1/3\) and are saddles. The configuration \((0,0)\) is not a minimum for any \(w\). At \(w = 1/3\) the anti-aligned equilibria are not minima either. Along the path \(s = t\), \(d^{2} = 1/3 - 3t^{2}\), the cost is \(V = 4/9 - 4t^{4}\), which is lower than its value at the equilibrium for every \(t \neq 0\) with \(|t| < 1/3\).\par}
\end{infobox}

\section{Scope and limitations}

Lemma~1, Propositions~1 and 2 and Corollary~1 are exact on a structural ray. They require that every landscape-forming coefficient is rescaled, that the functional map, the representation with its normalization, the normalized architecture and the admissible-path rules are fixed, and that the occupied basin and its minimum are identified by rules invariant under positive rescaling. The elements, the partial alternatives with their destination sets \(D_{\nu}\), the collective alternatives and the criterion \(\theta\) are declared, not derived, and every result is relative to these declarations. Partial-alternative barriers measure cohesion only to the extent that the cost of a partial alternative is due to the relations between the part and the rest of the system.

Propositions~3 to 5 and Corollary~2 concern a coupling ray with a common and fixed intrinsic restoring rate. Proposition~3 requires symmetric non-negative coupling and gives a sufficient condition for the uniqueness of the rest state. The identification of \(\sigma = 1\) with the appearance of non-zero equilibria requires in addition a response with unit slope at rest and the supercritical emergence of a branch of non-zero equilibria through a real leading eigenmode. Propositions~4 and 5 and Corollary~2 require linear response. Proposition~5 and Corollary~2 require symmetric non-negative coupling below threshold. With couplings of mixed sign the monotonic decrease of transmission is not guaranteed. The inverse proportionality to coupling-based plasticity is exact in the two-element model and for the direct-link contribution in a larger network. In a network the general statement is that every gain is at least halved when coupling-based plasticity is doubled. The transmission criterion \(\varepsilon\) is declared, and the blocks are relative to it.

The bistable model of Box~1 belongs to a different class from the restoring model of Propositions~3 to 5. Its elements have alternatives of their own, whereas an isolated element of the restoring model has only its rest state. The emergence of partial minima therefore depends on these intrinsic alternatives and on the specific landscape, and the threshold \(w = 1/3\) holds for this landscape only. The existence of partial minima at weak coupling is more general. In smooth potential systems, configurations in which uncoupled elements occupy different nondegenerate minima persist as nearby strict local minima when coupling is sufficiently weak. This result does not imply that increasing plasticity always creates partial minima, nor that collective alternatives disappear.

The results concern structural costs and equilibria. No statement is made about time or about transition probabilities, which require a declared dynamical law.

\section{Conclusion}

The structural organization that constrains the alternatives of a system as a whole also constrains those of its parts. Weakening this constraint, that is, increasing plasticity, therefore has two sides. When all structural coefficients weaken in the same proportion, the barriers toward collective and partial alternatives are lowered by the same factor. Which of the two becomes accessible first is set by the architecture, not by the level of plasticity. When only the coupling between elements weakens, under the stated conditions, the elements transmit change to one another progressively less, and the system divides, at a fixed level of transmission, into blocks that can only split further. When the elements have alternatives of their own, sufficiently weak coupling allows a part to maintain a different functional state while the rest of the system retains its own. In the model solved here, this occurs while the collective alternatives persist.

Plasticity alone does not determine whether a system can change as a whole, through its parts, or both. Which alternatives are accessible also depends on how the system is organized and on whether its parts have alternatives of their own. Increasing plasticity can expand the possibilities for change beyond the system as a whole, to include those of its parts. Change can turn inside.

\section*{Acknowledgments}

The conception, the concepts and the theoretical argument presented here are entirely those of the author. Artificial intelligence assistants (Claude by Anthropic and ChatGPT by OpenAI, 2026) were used to assist with mathematical formalization, drafting, and writing the code used to compute Figure~\ref{fig:1}. The author verified every derivation and takes full responsibility for the content.

\section*{References}
\begin{list}{}{\setlength{\leftmargin}{1.5em}\setlength{\itemindent}{-1.5em}\setlength{\itemsep}{3pt}\setlength{\parsep}{0pt}}
\item \hypertarget{ref1}{}Beggs JM, Plenz D (2003) Neuronal avalanches in neocortical circuits. Journal of Neuroscience 23:11167--11177.
\item \hypertarget{ref2}{}Branchi I (2022) Plasticity in mental health: A network theory. Neurosci Biobehav Rev 138:104691.
\item \hypertarget{ref3}{}Branchi I (2023) A mathematical formula of plasticity: Measuring susceptibility to change in mental health and data science. Neurosci Biobehav Rev 152:105272.
\item \hypertarget{ref4}{}Branchi I (2026a) A theory of plasticity: capacity for change as inverse configurational constraint. \href{https://arxiv.org/abs/2609.25312v4}{arXiv:2609.25312v4}.
\item \hypertarget{ref5}{}Branchi I (2026b) Quantifying plasticity: A network-based framework linking structure to dynamical regimes. Neurosci Biobehav Rev 187:106765.
\item \hypertarget{ref6}{}Hopfield JJ (1984) Neurons with graded response have collective computational properties like those of two-state neurons. Proceedings of the National Academy of Sciences of the United States of America 81:3088--3092.
\item \hypertarget{ref7}{}Horn RA, Johnson CR (2012) Matrix Analysis, 2nd Edition. Cambridge: Cambridge University Press.
\item \hypertarget{ref8}{}Katz L (1953) A new status index derived from sociometric analysis. Psychometrika 18:39--43.
\item \hypertarget{ref9}{}Larremore DB, Shew WL, Restrepo JG (2011) Predicting criticality and dynamic range in complex networks: effects of topology. Physical Review Letters 106:058101.
\item \hypertarget{ref10}{}Simon HA (1962) The architecture of complexity. Proceedings of the American Philosophical Society 106:467--482.
\item \hypertarget{ref11}{}Simon HA, Ando A (1961) Aggregation of variables in dynamic systems. Econometrica 29:111--138.
\item \hypertarget{ref12}{}Wales DJ (2003) Energy Landscapes: Applications to Clusters, Biomolecules and Glasses. Cambridge: Cambridge University Press.
\end{list}

\end{document}